\documentclass[letterpaper, 10 pt, conference]{ieeeconf}  %

\IEEEoverridecommandlockouts                              %

 \usepackage{mathrsfs}
 \usepackage{xcolor}
  \usepackage{mathtools}
\usepackage{graphicx,tikz}
\usetikzlibrary{calc,arrows.meta}

\usepackage{amsmath,amssymb,amsfonts}
\usepackage{graphicx}
\usepackage{algorithm,algorithmic}

\usepackage{textcomp}

\usepackage{setspace}
\usepackage{lipsum}

\usepackage{mathtools}
\usepackage{enumerate}

\usepackage{caption}
\usepackage{subcaption}
\usepackage{algorithm}
\usepackage{float}

\newtheorem{theorem}{Theorem}

\newtheorem{corollary}{Corollary}

\newtheorem{remark}{Remark}
\newtheorem{proposition}{Proposition}
\usepackage[hidelinks]{hyperref}

\makeatletter
\let\NAT@parse\undefined
\makeatother
\usepackage{cite}

\newtheorem{innerexample}{Example}

\newcommand{\abs}[1]{\left\lvert#1\right\rvert}

    {\begin{innerexample}[#1]\pushQED{\qed}}%
    {\popQED\end{innerexample}}
\title{\LARGE \bf
Global Exponential Stabilization of the Unicycle Tractor-Trailer in Polar Coordinates %
}

\author{Velimir Todorovski, Yebin Wang, Zhaolin Ren, Jordan Leung, and Miroslav Krsti\'{c} %
\thanks{
}
\thanks{V. Todorovski and M. Krstic are with the Department of Mechanical and Aerospace Engineering, UC San Diego, 9500 Gilman Drive, La Jolla, CA, 92093-0411, USA. Email: {\tt\small \{vtodorovski,mkrstic\}@ucsd.edu} This work was done while V. Todorovski was a research intern at Mitsubishi Electric Research Laboratories (MERL), Cambridge, MA 02139, USA. }
\thanks{Y. Wang, Z. Ren and J. Leung are with MERL. Email: \tt{\{yebinwang,zren,leung\}@merl.com}.}
}

\begin{document}

\maketitle
\thispagestyle{empty}
\pagestyle{empty}

\begin{abstract}
We present a smooth feedback law for parking a unicycle tractor-trailer. The design uses polar coordinates to bypass Brockett’s obstruction. We introduce range-normalized coordinates that encode the parking geometry and reveal a nonaffine strict feedback structure, enabling a nonconventional backstepping design for the unicycle tractor-trailer. The resulting feedback achieves global exponential stabilization in the normalized coordinates. Viewing the original polar coordinates as outputs then yields global exponential output stability in polar coordinates and almost global exponential attractivity in Cartesian coordinates. The design provides a control Lyapunov function satisfying the small control property and generates parking trajectories through feedback alone, aligning the tractor-trailer with the target while preventing jackknifing. Simulation validates the proposed design. 
\end{abstract}

\section{Introduction}
We present globally exponential \textit{output}-stabilizing %
control laws for the kinematic tractor-trailer where the tractor is modeled as a unicycle. %
To our knowledge, this is the first result to exploit the polar coordinates geometry to generate tractor-trailer parking trajectories solely through feedback.

The focus on feedback stabilization distinguishes the present work from approaches to trajectory tracking, path following, and motion planning~\cite{yang2025review,li2019tractor,tilbury1995trajectory,ljungqvist2019path,ma2025hierarchical,rouchon1993flatness,altafini2001feedback,astolfi2004}. In particular, stabilization to a set point is a fundamentally different control problem for nonholonomic vehicles~\cite{jiang2010controlling}, where the feedback design is constrained by the topology inherent to nonholonomic systems. Despite being globally controllable, the tractor-trailer model in Cartesian coordinates cannot be asymptotically stabilized by continuous time-invariant feedback, or by discontinuous time-invariant feedback, as established by Brockett, Ryan, Coron, and Rosier~\cite{brockett1983asymptotic,ryan1994brockett,coron1994relation}.

\begin{figure}[t]
\centering
\resizebox{0.98\linewidth}{!}{%
\begin{tikzpicture}[
    >=Stealth,
    draw=black,
    text=black,
    line width=.65pt,
    pics/trailer/.style={code={
        \draw[fill=white]
            (-.48,-.24) rectangle (.48,.24);
        \draw[line width=1.2pt]
            (0,-.275)--(0,.275);
        \draw[line width=2.5pt]
            (-.10,-.275)--(.10,-.275);
        \draw[line width=2.5pt]
            (-.10,.275)--(.10,.275);
    }},
    pics/tractor/.style={code={
        \draw[fill=white]
            (-.32,-.27) rectangle (.32,.27);
        \draw[line width=1.2pt]
            (0,-.305)--(0,.305);
        \draw[line width=2.5pt]
            (-.11,-.305)--(.11,-.305);
        \draw[line width=2.5pt]
            (-.11,.305)--(.11,.305);
    }}
]

\coordinate (T) at (-3.5,-2.1);
\coordinate (U) at ($(T)+(-25:1.85)$);
\coordinate (O) at (0,0);
\coordinate (Ud) at (1.85,0);

\draw[->] (-4.15,0)--(3.05,0);
\draw[->] (0,-3.55)--(0,.65);

\begin{scope}[draw=black!30,text=black!30]
    \pic at (O) {trailer};
    \pic at (Ud) {tractor};

    \draw[line width=1pt] (O)--(Ud);
    \draw[->] (O)--($(O)+(1.12,0)$);
    \draw[->] (Ud)--($(Ud)+(1.00,0)$);

    \fill[black!30] (O) circle(1.5pt);
    \fill[black!30] (Ud) circle(1.5pt);
\end{scope}

\pic[rotate=-25] at (T) {trailer};
\pic[rotate=35] at (U) {tractor};

\draw[densely dotted]
    (T)--(T |- O) node[above] {$x$};
\draw[densely dotted]
    (T)--(O |- T) node[right] {$y$};

\draw[line width=1pt]
    (T)--(U) node[midway,below=5pt] {$d$};

\draw[->] (T)--($(T)+(-25:1.12)$);
\draw[->] (U)--($(U)+(35:1.00)$);

\fill (T) circle(1.5pt);
\fill (U) circle(1.5pt);

\draw[dashed]
    (T)--(O) node[pos=.74,above left] {$\rho$};

\fill (O) circle(1.6pt);
\node[above left=9pt] at (O) {$0$};

\draw[densely dotted]
    (U)--($(U)+(1.08,0)$);

\draw[->]
    ($(T)+(1.90,0)$)
    arc[start angle=0,end angle=30.9638,radius=1.90];
\node[inner sep=1pt]
    at ($(T)+(18:2.10)$) {$\delta$};

\draw[->]
    ($(T)+(.80,0)$)
    arc[start angle=0,end angle=-25,radius=.80];
\node[inner sep=1pt]
    at ($(T)+(-12.5:1.03)$) {$\xi$};

\draw[->]
    ($(T)+(-25:1.32)$)
    arc[start angle=-25,end angle=30.9638,radius=1.32];
\node[inner sep=1pt]
    at ($(T)+(12:1.53)$) {$\gamma$};

\draw[->]
    ($(U)+(.73,0)$)
    arc[start angle=0,end angle=35,radius=.73];
\node[inner sep=1pt]
    at ($(U)+(20:1.00)$) {$\theta$};

\end{tikzpicture}%
}
\captionsetup{labelfont={color=black},textfont={color=black}}
\caption{Trailer-centered parking geometry. The trailer axle center is
$(x,y)$, the headings are $\xi$ and $\theta$, and the hitch length is $d$.
The range $\rho$ and polar angle $\delta$ are measured from the trailer
to the target. The lighter configuration illustrates the desired alignment.}
\label{fig:tt_cord}
\end{figure}
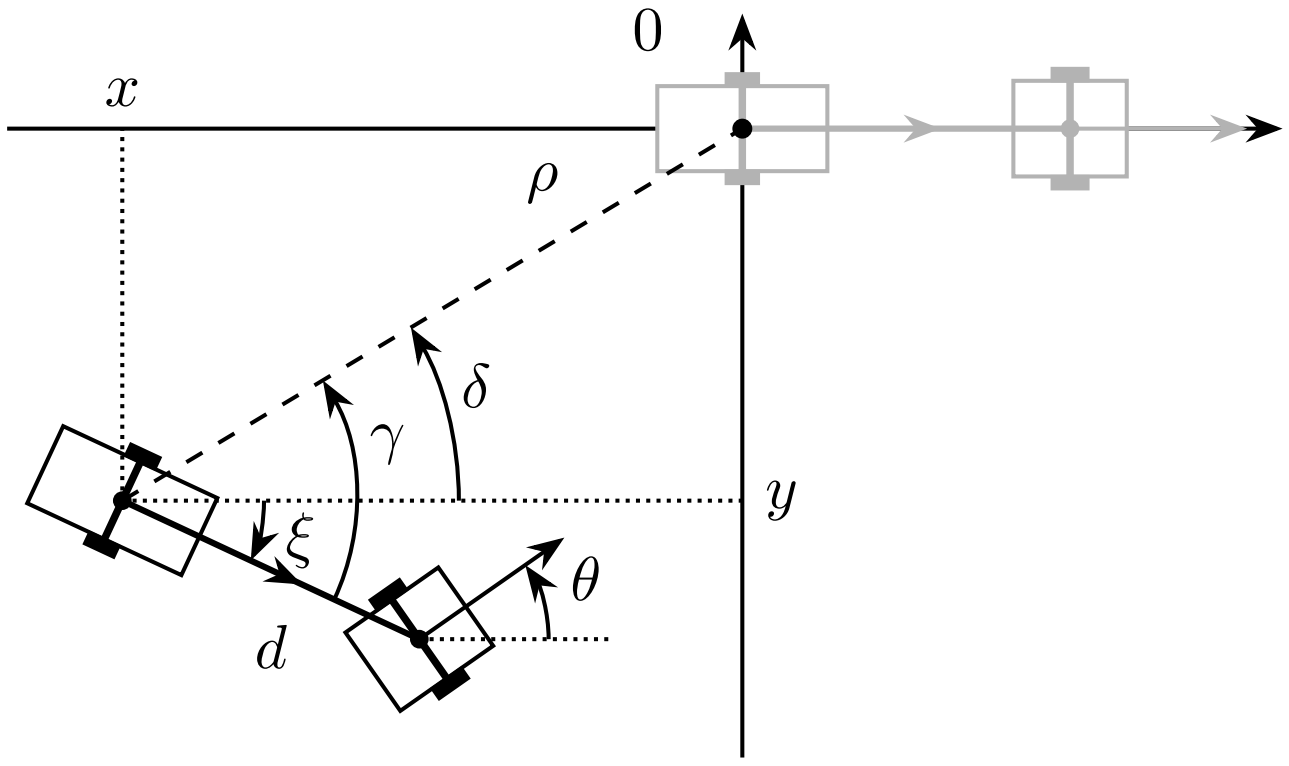

Existing tractor-trailer methods circumvent these obstructions using time-varying feedback~\cite{sordalen1993conversion,sordalen1993exponential,lizarraga2001approximation,vendittelli2000stabilization}. These methods produce oscillatory trajectories that are undesirable when maneuvering in confined spaces.
Combining time-varying stabilization of the unicycle with a separate stage for aligning the trailer with the tractor has also been proposed in~\cite{khalaji2016stabilization}, with no guarantees on the stabilization of the full configuration. 
Other alternatives include vector field orientation and transverse function control approaches, which provide only practical stabilization in Cartesian coordinates and can leave the trailers misaligned~\cite{michalek2012vfo,pazderski2012transverse} and tighter error bounds require highly oscillatory control inputs.

This work extends recent polar coordinate stabilization
results for unicycles, bicycles, and 3D nonholonomic
vehicles~\cite{todorovski2026nonholonomicrobotparkingfeedback,
kim2025nonholonomicrobotparkingfeedback,todorovski2026global,
kim2026spherical3d} to unicycle tractor-trailer systems.
Unlike the unicycle, whose heading is independently actuated,
the trailer's heading rate is proportional to the product of
the tractor's longitudinal velocity and the sine of the
relative angle between the tractor and trailer.
Thus, the trailer cannot change its heading when the
tractor is not moving, and the unicycle
designs cannot be applied directly.

A closer starting point is the bicycle model-based design
in~\cite{todorovski2026global}, which uses range-normalized
coordinates and acceleration feedback to regulate the
bicycle's longitudinal velocity, while assigning its
steering angle directly.
However, for the tractor-trailer, the relative angle between
the tractor and trailer plays the role of the bicycle's
steering angle, but cannot be assigned directly.
In this work, we use range-normalized coordinates to encode
the parking geometry of the tractor-trailer system and design smooth feedback laws through
backstepping, with a control Lyapunov function (CLF) satisfying
the small control property in the normalized coordinates.
The design yields global exponential output
stability~\cite{karafyllis2024global} in polar coordinates
and almost global exponential attractivity in Cartesian
coordinates for all initial configurations in which the
trailer is away from the target position and the
no jackknifing condition holds. In our companion paper~\cite{todorovski2027adaptive},
we sacrifice the exponential convergence guarantee to accommodate
an unknown hitch length, achieving asymptotic convergence.
The present design can be implemented using the tractor's position,
while the adaptive design requires measuring the trailer's position, as well.

\section{Cartesian and Polar Tractor-Trailer Models}
\begin{table}[t]
\renewcommand\arraystretch{1.3}
\centering
\begin{tabular}{|l|l|l|}
\hline
\textbf{Polar Coordinates}  & \textbf{Description} \\
\hline
$\rho = \sqrt{x^2 + 
y^2}$  & Distance to origin \\
\hline
$\delta = \text{{\rm atan2}}(y ,x )  + \pi$ & Polar  angle
\\
\hline
$\gamma = \delta - \xi$  & Line-of-sight (LoS) angle   \\
\hline
$\varphi = \tan(\theta - \xi)$  &No jackniffing rel. heading\\
\hline
\end{tabular}
\caption{Polar coordinates and their expressions in terms of Cartesian coordinates from the trailer's perspective. 
}
\label{tab:polar_coordinates}
\end{table}

We consider the following kinematic tractor-trailer model
\vspace{-\baselineskip}
\begin{subequations}
\label{eq:uni_tractor_trailer}
    \begin{align}
        \dot{x}_{\rm u} &= v \cos \theta \,,  \\
        \dot{y}_{\rm u} &= v \sin \theta \,,  \\
        \dot{\theta} & = \omega \,, \\ 
        \dot{\xi} &= \frac{v}{d} \sin(\theta - \xi) \,,
    \end{align}
\end{subequations}
where $(x_{\rm u},y_{\rm u})$ is the position of the tractor in Cartesian coordinates, $\theta$ is the tractor's heading angle, $\xi$ is the trailer's heading angle, and $d > 0$ is the hitch length. The control inputs are the longitudinal velocity $v$ 
and the angular velocity $\omega$. Note that the tractor is modeled as a unicycle.

For the control design, it is convenient to describe the translational motion using the position of the trailer axle rather than that of the tractor. To this end, we introduce the  change of state variables
\begin{equation}
    x = x_{\rm u} - d \cos \xi\,, \quad y = y_{\rm u} - d \sin \xi \,,
\end{equation}
with which we get 
\begin{subequations}
\label{eq:sordalen_tractor_trailer}
\begin{align}
    \dot{x}&= v \cos(\theta-\xi)\cos\xi \,, \\
    \dot{y} &= v \cos(\theta-\xi)\sin\xi \,, \\
    \dot{\xi} &= \frac{v}{d}\sin(\theta-\xi) \,, \\
    \dot{\theta} &= \omega.
\end{align}
\end{subequations}
Here $(x(t),y(t))$ denote the Cartesian coordinates of the trailer axle center, while all other variables retain their definition from \eqref{eq:uni_tractor_trailer}. 

\subsection{Polar representation}
The tractor-trailer model \eqref{eq:sordalen_tractor_trailer} in polar coordinates is %
represented by
\begin{subequations}
\label{eq:polar_tractor_trailer}
\begin{align}
\dot{\rho}
&=
-\frac{v}{\sqrt{1+\varphi^2}}\cos\gamma,
\\
\dot{\delta}
&=
\frac{v}{\rho\sqrt{1+\varphi^2}}\sin\gamma,
\\
\dot{\gamma}
&=
\frac{v}{\sqrt{1+\varphi^2}}
\left(
\frac{\sin\gamma}{\rho}
-\frac{\varphi}{d}
\right),
\\
\dot{\varphi}
&=
(1+\varphi^2)\omega
-\frac{v}{d}\varphi\sqrt{1+\varphi^2}.
\end{align}
\end{subequations}
The corresponding definitions of the polar coordinates are provided in Table~\ref{tab:polar_coordinates} and can be visualized in Fig.~\ref{fig:tt_cord}. 
In addition to describing the system dynamics, we impose a constraint on the relative angle between the tractor and the trailer to prevent jackknifing, a phenomenon in which the tractor and trailer fold toward one another.
Specifically, we require $\theta-\xi$ to remain in $(-\pi/2,\pi/2)$. This constraint is encoded through the coordinate $\varphi=\tan(\theta-\xi)$ and boundedness of $\varphi$ ensures that this constraint is maintained.

Since the polar coordinates are only valid on the set $\{\rho > 0\}$ and  $\varphi \in \mathbb R$, we introduce the state space
\begin{align}
\mathcal{S} := \left\{ \rho > 0 \right\} \times \mathbb{R}^3,
\label{eq:ss_S}
\end{align}
on which the states $(\rho,\delta,\gamma,\varphi) \in \mathcal{S}$ evolve 
and for each $(\rho,\zeta_1,\zeta_2,\zeta_3) \in \mathcal{S}$, we define the norm
\begin{align}
|(\rho,\zeta)|_{\mathcal{S}}
:= \rho + |\zeta_1| + |\zeta_2| + |\zeta_3|.
\label{eq:metric_S}
\end{align}
In Cartesian coordinates, the Brockett--Ryan--Coron--Rosier necessary conditions rule out continuous time-invariant stabilizers for the tractor-trailer model \eqref{eq:sordalen_tractor_trailer}. In the polar coordinates (cf. Tab.~\ref{tab:polar_coordinates}), these conditions do not apply, since these coordinates are only defined on $\{\rho>0\}$ and \eqref{eq:polar_tractor_trailer} has a singularity at $\rho=0$. Thus, the polar transformation removes this particular obstruction, but by itself does not imply the existence of a smooth static stabilizer. 

We further simplify \eqref{eq:polar_tractor_trailer}, by choosing the inputs as 
\begin{align}
    v &= \tilde v\sqrt{1+\varphi^2}, \label{eq:v_tt}\\
    \omega &= \tilde\omega+\frac{\tilde v}{d}\varphi,
    \label{eq:omega_tt}
\end{align}
where $\tilde v$ and $\tilde \omega$ are auxiliary forward and angular velocity inputs. With \eqref{eq:v_tt} and \eqref{eq:omega_tt}, system \eqref{eq:polar_tractor_trailer} becomes 
\begin{subequations}
\label{eq:ackermann_polar}
\begin{align}
    \dot\rho &= -\tilde v\cos\gamma, \\
    \dot\delta &= \frac{\tilde v}{\rho}\sin\gamma, \\
    \dot\gamma &= \tilde v\left(\frac{\sin\gamma}{\rho}
                              -\frac{\varphi}{d}\right), \label{eq:gamma_dot}\\
    \dot\varphi &= (1+\varphi^2)\tilde\omega.
\end{align}
\end{subequations}

\section{Backstepping Through Polar and Range-Normalized Coordinates}

The controller construction begins by introducing range-normalized angular coordinates to encode alignment with the target as the remaining distance decreases. We then rewrite the polar model \eqref{eq:ackermann_polar} to expose its strict-feedback structure and select the longitudinal velocity $\tilde v$. Finally, the strict-feedback structure allows us to treat $\varphi$ as a virtual steering input, design its desired value, and backstep through its dynamics to obtain the control law for $\tilde\omega$.

\subsection{Parking geometry via range-normalized coordinates}

The LoS angle $\gamma$ is measured relative to the trailer heading $\xi$ and it can change only when the tractor moves. During a human-like parking maneuver, the trailer aligns its heading with the desired
orientation as it approaches the target position. %
To encode this geometry, we introduce the range-normalized angles
\begin{align} \label{eq:bar_delta_gamma}
    \bar\delta = \frac{\delta}{\rho}, \quad \bar\gamma = \frac{\gamma}{\rho}.
\end{align}
Keeping these variables bounded ensures that the polar
angle $\delta$ and the LoS angle $\gamma$ vanish at least
as fast as the distance $\rho$. Thus, the trailer 
approaches the target with its heading
already nearly aligned to the target orientation. Since $\rho>0$ on the state
space \eqref{eq:ss_S}, this normalization is well defined
and imposes no additional restriction on $\mathcal S$.
Applying \eqref{eq:bar_delta_gamma} to
the polar model \eqref{eq:ackermann_polar} yields
\begin{subequations}
\label{eq:good_for_backstepping}
\begin{eqnarray}
    \dot\rho &=& -\tilde v\cos(\rho\bar\gamma), \\
    \dot{\bar\delta}
    &=& \frac{\tilde v}{\rho}
    \left[
        \bar\gamma\operatorname{sinc}(\rho\bar\gamma)
        +\bar\delta\cos(\rho\bar\gamma)
    \right], \\
    \dot{\bar\gamma}
    &=& \frac{\tilde v}{\rho}
    \left[
        \bar\gamma\operatorname{sinc}(\rho\bar\gamma)
        +\bar\gamma\cos(\rho\bar\gamma)
        -\frac{\varphi}{d}
    \right], \label{eq:bar_gamma_dot}\\
    \dot\varphi &=& (1+\varphi^2)\tilde\omega, \label{eq:dot_varphi}
\end{eqnarray}
\end{subequations}
where $\operatorname{sinc}(s)=\sin(s)/s$ for $s\ne0$
and $\operatorname{sinc}(0)=1$. 

The introduction of the range-normalized coordinates \eqref{eq:bar_delta_gamma} also addresses
a difficulty in the steering design. For an aligned
approach, $\gamma=0$, the radial equation in
\eqref{eq:ackermann_polar} reduces to $\dot\rho=-\tilde v$.
Choosing $\tilde v=k\rho$, with $k>0$, gives exponential
decay of the distance while bringing the vehicle to rest.
This motivates a velocity proportional to the remaining
distance, which also cancels the $1/\rho$ factor in the
angular dynamics. However, \eqref{eq:gamma_dot} then becomes
$\dot\gamma=k\sin\gamma-(k\rho/d)\varphi$.
The coefficient of $\varphi$ vanishes as $\rho\to0$,
so a direct backstepping design would require division
by $\rho$. In the normalized equation
\eqref{eq:bar_gamma_dot}, the same velocity choice gives
the coefficient $-\tilde v/(d\rho)=-k/d<0$.
Thus, normalization permits the velocity to vanish
while preserving the nonvanishing virtual input $\varphi$ used in standard strict-feedback backstepping.

The design proceeds through two backstepping steps.
First, we treat the LoS angle $\gamma=\rho\bar\gamma$
as a virtual control for $(\rho,\bar\delta)$ and choose
its desired value together with the longitudinal velocity
to provide damping in these two states. 
This step differs
from standard strict-feedback backstepping because
$\gamma$ enters through sine and cosine. 
By exploiting particular trigonometric identities, we introduce the normalized error between $\gamma$
and its desired value as the backstepping variable.
With the velocity
fixed, the nonvanishing coefficient of $\varphi$
then allows us to choose a stabilizing design for the
the augmented $(\rho,\bar\delta,\bar\gamma)$-subsystem.
Second, since $\varphi$ is a state, its desired value
cannot be imposed directly. We backstep  \eqref{eq:dot_varphi} to obtain
the actual steering input $\tilde\omega$. This step completes
the stabilization design of the full system.

\subsection{Trigonometric backstepping parking control design} 
To express the trigonometric terms in
\eqref{eq:good_for_backstepping} in a form suitable for our
backstepping design, we introduce the following bounded functions
\begin{align}
\psi_1(r,s)
&= \frac{\cos(r-s)-\cos(s)}{r},
\label{eq:psi_1_definition}\\
\psi_2(r,s)
&= \frac{\partial\psi_1(r,s)}{\partial s}
= \frac{\sin(r-s)+\sin(s)}{r}.
\label{eq:psi_2_definition}
\end{align}
At $r=0$, we define $\psi_1(0,s)=\sin s$ and
$\psi_2(0,s)=\cos s$ by taking the limits as $r\to0$.
With these definitions, both functions are $C^\infty$
in $(r,s)$ and satisfy $|\psi_1(r,s)|\le1$ and
$|\psi_2(r,s)|\le1$ for all $(r,s)\in\mathbb{R}^2$.
In particular, $\psi_1(0,0)=0$ and $\psi_2(0,0)=1$.
These values also hold at $(0,2n\pi)$, so that
$\psi_1(0,2n\pi)=0$ and $\psi_2(0,2n\pi)=1$
for all $n\in\mathbb{Z}$.
Using \eqref{eq:psi_1_definition} and
\eqref{eq:psi_2_definition}, we rewrite
\eqref{eq:good_for_backstepping} as
\begin{subequations}
\label{eq:rewritten_normalized_polar_sordalen}
\begin{align}
\dot\rho
=&
-\tilde v
\cos\!\bigl(\rho(\bar z-\bar\gamma)\bigr)
+\tilde v \psi_1(\rho \bar{z}, \gamma) \rho \bar{z},
\\[1mm]
\dot{\bar\delta}
=&
\frac{\tilde v}{\rho}
\Bigg[
-\frac{
\sin\!\bigl(\rho(\bar z-\bar\gamma)\bigr)
}{\rho}
+ \bar\delta
\cos\!\bigl(\rho(\bar z-\bar\gamma)\bigr) \nonumber \\
&\qquad \qquad + 
\bar{z} \left[\psi_2(\rho \bar{z},\gamma) 
- \psi_1(\rho \bar{z},\gamma) \rho \bar{\delta} \right] 
\Bigg],
\\[1mm]
\dot{\bar\gamma}
={}&
\frac{\tilde v}{\rho}
\Bigg[
-\frac{
\sin\!\bigl(\rho(\bar z-\bar\gamma)\bigr)
}{\rho}
 +\bar\gamma
\cos\!\bigl(\rho(\bar z-\bar\gamma)\bigr) \nonumber \\ &\qquad + \bar{z}  \left[ \psi_2(\rho \bar{z},\gamma) 
-\psi_1(\rho \bar{z}, \gamma) \rho \bar{\gamma}  \right]%
-\frac{\varphi}{d}
\Bigg],
\\[1mm]
\dot\varphi
={}&
(1+\varphi^2)\tilde\omega\,,
\end{align}
\end{subequations}
where $\bar z$ is an auxiliary variable introduced for the backstepping design.
 To exploit the structure of \eqref{eq:rewritten_normalized_polar_sordalen}, in addition to \eqref{eq:psi_1_definition} and \eqref{eq:psi_2_definition}, the following trigonometric identities play an equally important role
\begin{equation}
\cos(\arctan(s)) = \frac{1}{N(s)}, 
\quad
\sin(\arctan(s)) = \frac{s}{N(s)},
\end{equation}
where
\begin{equation}
N(s) = \sqrt{1+s^2}\,, \label{eq:N(s)}
\end{equation}
and hence \(N(s) \ge 1\) for all \(s \in \mathbb{R}\).
Then, analogous to the exponentially stabilizing designs for the unicycle   \cite{todorovski2026nonholonomicrobotparkingfeedback,kim2025nonholonomicrobotparkingfeedback} and the bicycle~\cite{todorovski2026global}, 
we introduce the backstepping transformation 
\begin{equation}
    \boxed{\bar{z} = \bar{\gamma} + \frac{\arctan(k_2 \rho \bar{\delta})}{\rho}\,,  \quad k_2 > 1 \,, }\label{eq:backstepping_z}
\end{equation}
where the backstepping stabilizing term $\arctan(k_2 \rho\bar{\delta})/\rho$ in \eqref{eq:backstepping_z} is bounded and tends to $k_2 \bar{\delta}$ as $\rho$ goes to zero.
Taking into consideration that $\rho (\bar{z} - \bar{\gamma}) = \arctan(k_2 \rho \bar{\delta})$ and substituting \eqref{eq:backstepping_z} in \eqref{eq:rewritten_normalized_polar_sordalen}, we obtain 
{\allowdisplaybreaks
\begin{subequations}
\label{eq:rewritten_normalized_polar_sordalen_2}
\begin{align}
\dot\rho
&=
-\tilde v \frac{1}{N(k_2 \rho \bar{\delta})}
+\tilde v \psi_1(\rho \bar{z}, \gamma) \rho \bar{z},
\\[1mm]
\dot{\bar\delta}
&=
\frac{\tilde v}{\rho}
\Bigg[
- \frac{(k_2-1)\bar{\delta}}{N(k_2 \rho \bar{\delta})}
+ 
\bar{z} \left[\psi_2(\rho \bar{z},\gamma) 
- \psi_1(\rho \bar{z},\gamma) \rho \bar{\delta} \right] 
\Bigg],
\\[1mm]
\dot{\bar z}
&=
\frac{\tilde v}{\rho}
\Bigg[ \left( \frac{1}{N(k_2\rho\bar\delta)}
-\rho\psi_1(\rho\bar z,\gamma)\bar z \right) \bar z 
-\left(
1+\frac{k_2}{N^2(k_2\rho\bar\delta)}
\right)  \nonumber \\
&\qquad \quad \times \left(
\frac{k_2\bar\delta}{N(k_2\rho\bar\delta)}
-\psi_2(\rho\bar z,\gamma)\bar z
\right)
 -\frac{\varphi}{d}
\Bigg],
\\[1mm]
\dot\varphi
&={}
(1+\varphi^2)\tilde\omega.
\end{align}
\end{subequations}
}
The first two equations contain damping terms when
$\bar z=0$. We therefore choose the longitudinal velocity
to obtain exponential decay of $\rho$ and $\bar\delta$
on this set. We then treat $\varphi$ as a virtual input
to stabilize the $(\rho,\bar\delta,\bar z)$-subsystem,
and use $\tilde\omega$ to realize the desired $\varphi$. To this end, choose
\begin{equation}
    \boxed{\tilde{v} = k_1\rho N(k_2 \rho \bar{\delta}), \quad k_1 > 0}. \label{eq:tilde_v}
\end{equation}
Substituting \eqref{eq:tilde_v} in \eqref{eq:rewritten_normalized_polar_sordalen_2} yields
{\allowdisplaybreaks
\begin{subequations}
\label{eq:rewritten_normalized_polar_sordalen_3}
\begin{align}
\frac{\dot\rho}{k_1}
=&
- \rho 
+ \rho^2 N(k_2 \rho \bar{\delta}) \psi_1(\rho \bar{z}, \gamma)  \bar{z},
\\[1mm]
\frac{\dot{\bar\delta}}{k_1}
=&
- (k_2-1)\bar{\delta}
+ 
 N(k_2 \rho \bar{\delta}) \left[\psi_2(\rho \bar{z},\gamma) 
- \psi_1(\rho \bar{z},\gamma) \rho \bar{\delta} \right] \bar{z} 
\\[2mm]
\frac{\dot{\bar z}}{k_1}
=&
 \left[ 1
-\rho  N(k_2 \rho \bar{\delta}) \psi_1(\rho\bar z,\gamma)\bar z \right] 
 -\left(1 +
 \frac{k_2}{ N^2(k_2 \rho \bar{\delta})}  
\right)
\nonumber \\[2mm]
&\times
\left(
k_2\bar\delta
- N(k_2 \rho \bar{\delta}) \psi_2(\rho\bar z,\gamma)\bar z
\right)
 -  N(k_2 \rho \bar{\delta}) \frac{\varphi}{d}\,,
\\[2mm]
\dot\varphi
={}&
(1+\varphi^2)\tilde\omega,
\end{align}
\end{subequations}
}
whose range-normalized states $(\rho,\bar{\delta},\bar{z},\varphi)$ evolve on $\mathcal{S}$\footnote{The LoS angle $\gamma$ is retained in the arguments of
$\psi_1$ and $\psi_2$ for brevity. By
\eqref{eq:backstepping_z}, it is recovered from
$\gamma=\rho\bar z-\arctan(k_2\rho\bar\delta)
$. Thus, the dynamics in
\eqref{eq:rewritten_normalized_polar_sordalen_3}
depend only on the states $(\rho,\bar\delta,\bar z,\varphi)$
and the input $\tilde\omega$.}.

With the velocity specified by \eqref{eq:tilde_v}, 
the singularity at $\rho = 0$ present in \eqref{eq:rewritten_normalized_polar_sordalen_2} is removed and system \eqref{eq:rewritten_normalized_polar_sordalen_3} is well posed.
We next
treat $\varphi$ as a virtual steering input.
We design its desired value to stabilize the
$(\rho,\bar\delta,\bar z)$ subsystem by using its effect
on $\dot{\bar z}$ to compensate for the terms involving
$\bar z$ in $\dot\rho$ and $\dot{\bar\delta}$.
We then backstep this virtual design through the
relative angle dynamics $\dot\varphi$ to obtain the
control law for $\tilde\omega$.
This step must ensure convergence to the desired
relative angle while preserving the no jackknifing
condition, an additional state constraint absent
from the bicycle design.
\subsection{Design of the virtual steering input $\varphi$}
To choose a desired value of the virtual steering input
$\varphi$ that stabilizes the $(\rho,\bar\delta,\bar z)$
subsystem of \eqref{eq:rewritten_normalized_polar_sordalen_3},
we consider the Lyapunov function candidate
\begin{equation}
\label{eq:virtual_control_tractor_trailer_V1}
V_1 =
\frac{1}{2k_1}
\left(
\rho^2+\bar\delta^2+\bar z^2
\right).
\end{equation}
Its time derivative along \eqref{eq:rewritten_normalized_polar_sordalen_3}
satisfies
{\allowdisplaybreaks
\begin{align}
\dot V_1
&={}
-\rho^2-(k_2-1)\bar\delta^2 +    \bar{z}^2  \nonumber \\[2mm] &+ 
\bar z N(k_2 \rho \bar{\delta})  \psi_1(\rho \bar{z},\gamma) \rho  \left(\rho^2 - \bar{\delta}^2 - \bar{z}^2\right)   
\nonumber\\[2mm]
&
 + \bar z N(k_2 \rho \bar{\delta}) \left(1 + \frac{k_2}{N^2(k_2 \rho \bar{\delta})}\right) \nonumber \\[2mm] &\times \left[ \left( \left(1 + \frac{k_2}{N^2(k_2\rho \bar{\delta})}\right)^{-1}\bar{\delta} + \bar{z}\right)\psi_2(\rho \bar{z},\gamma)-  \frac{k_2\bar{\delta}}{N(k_2\rho \bar{\delta})} \right] \nonumber \\[2mm]
 &- \bar z N(k_2 \rho \bar{\delta})  \frac{\varphi}{d}.
\label{eq:V_1_dot_basic}
\end{align}
}
Note that, a direct choice of the virtual input $\varphi$ can already make
$\dot V_1$ in \eqref{eq:V_1_dot_basic} negative definite, but the
resulting expression is involved and difficult to interpret.
We therefore simplify the terms in $\dot V_1$ before
selecting $\varphi$. For brevity, we omit the arguments and use
$N=N(k_2\rho\bar\delta)$,
$\psi_1=\psi_1(\rho\bar z,\gamma)$, and
$\psi_2=\psi_2(\rho\bar z,\gamma)$ throughout the
subsequent derivations.
Considering the fact that $\abs{\psi_i} \le 1$, $i=1,2$, using Young's inequality we simplify the following expression in \eqref{eq:V_1_dot_basic} as
\begin{equation}
    \bar z N \psi_1 \rho  \left(\rho^2 - \bar{\delta}^2 - \bar{z}^2\right) \le \frac{\rho^2}{2} + \frac{\bar{z}^2 N^2}{2}(\rho^2 + \bar{\delta}^2 + \bar{z}^2)^2.
    \label{eq:upper_b1}
\end{equation}
Then, expanding the product in \eqref{eq:V_1_dot_basic} yields
\begin{align}
\bar{z}N&
\left(
1+\frac{k_2}{N^2}
\right)
\Bigg[
\left(
\left(
1+\frac{k_2}{N^2}
\right)^{-1}
\bar{\delta}
+\bar{z}
\right)
\psi_2
-\frac{k_2\bar{\delta}}{N}
\Bigg]
\nonumber\\[2mm]
\le{}&
\left(
N
+k_2
+\frac{k_2^2}{N^2}
\right)
\left|\bar{\delta}\bar{z}\right|
+
\left(
N
+\frac{k_2}{N}
\right)
\bar{z}^2.
\label{eq:expanded_psi2_term}
\end{align}
Since \(N(k_2\rho\bar{\delta})\geq 1\), the terms in \eqref{eq:expanded_psi2_term} can be further simplified as follows 
$N+k_2+\frac{k_2^2}{N^2}
\leq (1+k_2+k_2^2)N$,
and
$N+\frac{k_2}{N}\leq (1+k_2)N^2$.
Furthermore, Young's inequality
gives
$(1+k_2+k_2^2)
N
\left|\bar{\delta}\bar{z}\right|
\leq{}
\frac{k_2-1}{2}\bar{\delta}^2
+
\frac{(1+k_2+k_2^2)^2}{2(k_2-1)}
N^2
\bar{z}^2$.
Consequently,
\begin{align}
&
\bar{z}N
\left(
1+\frac{k_2}{N^2}
\right)
\Bigg[
\left(
\left(
1+\frac{k_2}{N^2}
\right)^{-1}
\bar{\delta}
+\bar{z}
\right)
\psi_2
-\frac{k_2\bar{\delta}}{N}
\Bigg]
\nonumber\\[2mm]
&\qquad  \leq 
\frac{k_2-1}{2}\bar{\delta}^2
+
K N^2(k_2 \rho \bar{\delta})
\bar{z}^2\,,
\label{eq:final_psi2_polynomial_bound}
\end{align}
where
\begin{equation}
K = 
1+k_2
+
\frac{(1+k_2+k_2^2)^2}{2(k_2-1)} > 2\,. \label{eq:K_constant}
\end{equation}
Then, \eqref{eq:V_1_dot_basic} with \eqref{eq:upper_b1} and \eqref{eq:final_psi2_polynomial_bound}, becomes
\begin{equation}
\begin{aligned}[b]
   \dot V_1
&\le 
-\frac{\rho^2}{2}-\frac{k_2-1}{2}\bar\delta^2 \\[1mm]& + \left[ 1 + N^2 
   \frac{ 2K +  (\rho^2 + \bar{\delta}^2 + \bar{z}^2)^2  }{2}
  \right]  \bar{z}^2 
  -   \bar{z} N \frac{\varphi}{d}. \label{eq:dot_V1_before_backstepping}
\end{aligned}
\end{equation}
Now, let $k_3 > 0$ and
\begin{equation}
\hspace*{-0.2cm}
      \boxed{  \varphi^*  = \left[ k_3 + 1 +   
 N^2(k_2 \rho \bar{\delta}) \frac{ 2K +  (\rho^2 + \bar{\delta}^2 + \bar{z}^2)^2 }{2}
  \right]   \bar{z}} \label{eq:virtual_input_varphi}
\end{equation}
and choose the virtual input as $\varphi = d\varphi^*$. 
Then, 
\begin{align}
       \dot V_1 &\le -\frac{\rho^2}{2}-\frac{k_2-1}{2}\bar\delta^2   -   k_3 \bar{z}^2 N \nonumber \\ &- (N- 1)  \left[ 1 + N^2 
   \frac{ 2K +  (\rho^2 + \bar{\delta}^2 + \bar{z}^2)^2  }{2} \right]  \bar{z}^2. \label{eq:V1_dot_temp}
\end{align}
Since, $N  \ge 1$ and $1 + N^2  
   \frac{ 2K +  (\rho^2 + \bar{\delta}^2 + \bar{z}^2)^2  }{2} > 0$ implies that
       $- (N- 1)  \left[ 1 + N^2  
   \frac{ 2K +  (\rho^2 + \bar{\delta}^2 + \bar{z}^2)^2  }{2}  \right]  \bar{z}^2 \le 0$, we can upper bound \eqref{eq:V1_dot_temp} as
\begin{align}
 \dot V_1 \le -\frac{\rho^2}{2}-\frac{k_2-1}{2}\bar\delta^2   -   k_3 \bar{z}^2 \,, \label{eq:V_1_dot_final} 
   \end{align}
which is negative definite in $(\rho,\bar{\delta},\bar{\gamma})$ since $k_2 > 1$.
In the next section, we backstep \eqref{eq:virtual_input_varphi} through $\varphi$ and derive a steering controller $\tilde \omega$ for \eqref{eq:rewritten_normalized_polar_sordalen_3}.

\section{Exponential Behavior in Range-Normalized, Polar, and Cartesian Coordinates}
\subsection{Global exponential stability in normalized coordinates }
We introduce the steering error
\begin{equation}
    \eta=\varphi-d\varphi^*, \label{eq:eta}
\end{equation}
with $\varphi^*$ defined in \eqref{eq:virtual_input_varphi}.
Then, applying \eqref{eq:eta} to the system \eqref{eq:rewritten_normalized_polar_sordalen_3}, we obtain %
\begin{subequations}
\label{eq:rewritten_normalized_polar_sordalen_4}
\begin{align}
\frac{\dot\rho}{k_1}
&=
- \rho 
+ \rho^2 N(k_2 \rho \bar{\delta}) \psi_1(\rho \bar{z}, \gamma)  \bar{z}, \label{eq:rho_dot}
\\[1mm]
\frac{\dot{\bar\delta}}{k_1}
&=
- (k_2-1)\bar{\delta}
+ 
\bar{z}  N(k_2 \rho \bar{\delta}) \left[\psi_2(\rho \bar{z},\gamma) 
- \psi_1(\rho \bar{z},\gamma) \rho \bar{\delta} \right]  \label{eq:bar_delta_dot}
\\[1mm]
\frac{\dot{\bar z}}{k_1}
&=
 \left[ 1
-\rho  N(k_2 \rho \bar{\delta}) \psi_1(\rho\bar z,\gamma)\bar z \right] \bar z
-\left(1 +
 \frac{k_2}{ N^2(k_2 \rho \bar{\delta})} 
\right) \nonumber \\[2mm] &\times 
\left(
k_2\bar\delta
- N(k_2 \rho \bar{\delta}) \psi_2(\rho\bar z,\gamma)\bar z
\right)     - N(k_2 \rho \bar{\delta}) \left( \frac{\eta}{d}  + \varphi^* \right) \,, \label{eq:bar_z_dot}
\\[1mm]
\dot \eta
&=
(1+(\eta + d\varphi^*)^2)\tilde\omega - d  \dot{\varphi^*}
\end{align}
\end{subequations}
where the expression for the time-derivative $\dot \varphi^* $ is given in the Appendix.
The next theorem provides a steering design $\tilde\omega$ to ensure exponential convergence
of $(\rho,\bar\delta,\bar z,\eta)$ to zero.

\begin{theorem}
\label{thm:normalized_coordinates_exp_stability}
    Consider the system \eqref{eq:rewritten_normalized_polar_sordalen_4} in closed-loop with 
\begin{equation}
  \hspace*{-0.1cm} \tilde{\omega} = \frac{1}{1+(\eta +d\varphi^{*})^2} \left[-k_4 \eta + \frac{1}{d}N(k_2 \rho \bar{\delta}) \bar{z} + d  \dot{\varphi^*} \right]\,,  \label{eq:tilde_omega}
\end{equation}
    with $k_1,k_3,k_4 > 0$, $k_2 > 1$ and $K$ as in \eqref{eq:K_constant}, where $\varphi^*$ is given in \eqref{eq:virtual_input_varphi} and $\dot{\varphi^*}$ is given in Appendix and functions $\psi_1(r,s)$, $\psi_2(r,s)$ and $N(s)$ are defined in \eqref{eq:psi_1_definition}, \eqref{eq:psi_2_definition} and \eqref{eq:N(s)}, respectively. Then, there exist $C, \lambda > 0$ such that
    \begin{equation}
        \hspace*{-0.2cm} \abs{(\rho(t),\bar{\delta}(t), \bar{z}(t), \eta(t))}_{\mathcal{S}} \le C \abs{(\rho_0,\bar{\delta}_0, \bar{z}_0, \eta_0)}_{\mathcal{S}} {\rm e}^{-\lambda (t-t_0)}, \label{eq:exp_bound_singular_coordinates}
    \end{equation}
    for all $t\ge t_0$ on $\mathcal{S}$. 
\end{theorem}
\begin{proof}
Consider the Lyapunov function
\begin{equation}
V=V_1+\frac{\eta^2}{2}
=\frac{1}{2k_1}
\left(\rho^2+\bar\delta^2+\bar z^2\right)
+\frac{\eta^2}{2},
\label{eq:CLF_singular}
\end{equation}
where $V_1$ is defined in
\eqref{eq:virtual_control_tractor_trailer_V1}.
Substituting $\varphi=d\varphi^*+\eta$ from
\eqref{eq:eta} into \eqref{eq:V_1_dot_basic} and
using the estimates leading to \eqref{eq:V_1_dot_final}
gives
\begin{equation}
\dot V_1
\le
-\frac{\rho^2}{2}
-\frac{k_2-1}{2}\bar\delta^2
-k_3\bar z^2
-\frac{N}{d}\bar z\eta.
\label{eq:V1_dot_eta}
\end{equation}
The control law \eqref{eq:tilde_omega} reduces the
$\eta$ dynamics in
\eqref{eq:rewritten_normalized_polar_sordalen_4} to
\begin{equation}
\dot\eta=-k_4\eta+\frac{N}{d}\bar z.
\end{equation}
Consequently, the mixed terms cancel and
\begin{align}
\dot V \le
-\frac{\rho^2}{2}
-\frac{k_2-1}{2}\bar\delta^2
-k_3\bar z^2-k_4\eta^2
\le -cV,
\label{eq:dot_V_exp_sing}
\end{align}
where $c=\min\{k_1,\ k_1(k_2-1),\ 2k_1k_3,\ 2k_4\}>0$.
Thus, $V(t)\le V(t_0)e^{-c(t-t_0)}$ and the quadratic bounds on
\eqref{eq:CLF_singular} give
\eqref{eq:exp_bound_singular_coordinates} with
$C(k_1) > 0$ and $\lambda=\frac{c}{2}$.
\end{proof}

\begin{remark}
Theorem~\ref{thm:normalized_coordinates_exp_stability} 
establishes forward completeness of the solution of the closed-loop system \eqref{eq:rewritten_normalized_polar_sordalen_4} with \eqref{eq:tilde_omega}, as well as global exponential
stability (in the $\mathcal{KL}$ sense) of the origin. %
Although the coordinate transformations involve division
by $\rho$, the proof shows that $\rho(t)>0$ for every
finite $t\ge t_0$. Thus, the variables defined in
\eqref{eq:bar_delta_gamma}, \eqref{eq:backstepping_z}, and
\eqref{eq:eta} remain well defined along every solution
starting in $\mathcal S$.
Since $\varphi=\eta+d\varphi^*$ and
\eqref{eq:virtual_input_varphi} defines $\varphi^*$ as a
smooth function of $(\rho,\bar\delta,\bar z)$ that vanishes
at the origin, $\varphi$ remains bounded and converges
to zero. For the tractor-trailer, this also ensures
that the relative angle $\theta-\xi$ remains in $(-\pi/2,\pi/2)$.
Moreover, \eqref{eq:CLF_singular} is a global strict CLF
for \eqref{eq:good_for_backstepping}
on $\mathcal S$.
\end{remark}

\subsection{Global exponential output stability in polar coordinates}

\begin{proposition}
\label{prop:output_stab}
Consider \eqref{eq:ackermann_polar} in closed-loop with $\tilde v$ given by
\eqref{eq:tilde_v} and $\tilde \omega$ given by \eqref{eq:tilde_omega}, where
$k_1,k_3,k_4>0$ and $k_2>1$. Let
$\Theta := (\rho,\bar{\delta},\bar{z},\eta)^\top$.
Then, there exist
$C_{\rm p},C_{\tilde v},C_{\tilde\omega},\lambda>0$
such that
\begin{equation}
\begin{aligned}
&\abs{(\rho(t),\delta(t),\gamma(t),\varphi(t))}_{\mathcal S}\le
C_{\rm p}
\left(1+\abs{\Theta_0}_{\mathcal S}^{8}\right)
\abs{\Theta_0}_{\mathcal S}
e^{-\lambda(t-t_0)},
\end{aligned}
\label{eq:polar_bound}
\end{equation}
and
\begin{align}
\abs{\tilde v(t)}
&\le
C_{\tilde v}
\left(1+\abs{\Theta_0}_{\mathcal S}^{2}\right)
\abs{\Theta_0}_{\mathcal S}
e^{-\lambda(t-t_0)},
\label{eq:tilde_v_bound}\\
\abs{\tilde\omega(t)}
&\le
C_{\tilde\omega}
\left(1+\abs{\Theta_0}_{\mathcal S}^{10}\right)
\abs{\Theta_0}_{\mathcal S}
e^{-\lambda(t-t_0)}
\label{eq:tilde_omega_bound}
\end{align}
hold for every initial condition in $\mathcal S$ and
all $t\ge t_0$. The constants depend only on the
controller gains and $d$.
\end{proposition}

\begin{proof}
The corresponding norms of the normalized and polar
states are $\abs{\Theta}_{\mathcal S}
=\rho+\abs{\bar\delta}+\abs{\bar z}+\abs{\eta}$, and
$\abs{(\rho,\delta,\gamma,\varphi)}_{\mathcal S}
=\rho+\abs{\delta}+\abs{\gamma}+\abs{\varphi}$.
From \eqref{eq:bar_delta_gamma}, \eqref{eq:backstepping_z},
and \eqref{eq:eta}, we have
$\delta
=\rho\bar\delta$,
$\gamma =\rho\bar z-\arctan(k_2\rho\bar\delta)$ and
$\varphi=\eta+d\varphi^*$.
Since each component of $\Theta$ is bounded in
absolute value by $\abs{\Theta}_{\mathcal S}$ and
$\abs{\arctan(s)}\le\abs{s}$, it follows that
\begin{equation}
\abs{\delta}
\le\abs{\Theta}_{\mathcal S}^2, \quad
\abs{\gamma}
\le(1+k_2)\abs{\Theta}_{\mathcal S}^2.
\label{eq:gamma_bound}
\end{equation}
Furthermore,
$N^2(k_2\rho\bar\delta)
=1+k_2^2\rho^2\bar\delta^2
\le1+k_2^2\abs{\Theta}_{\mathcal S}^4$ and
$\rho^2+\bar\delta^2+\bar z^2
\le\abs{\Theta}_{\mathcal S}^2$.
Thus, \eqref{eq:virtual_input_varphi} gives
$\abs{\varphi^*}
\le
(1+k_3+K)\abs{\Theta}_{\mathcal S}
+\left(Kk_2^2+\frac12\right)
\abs{\Theta}_{\mathcal S}^5
+\frac{k_2^2}{2}\abs{\Theta}_{\mathcal S}^9$.
Using
$\abs{\Theta}_{\mathcal S}^5
\le\abs{\Theta}_{\mathcal S}
+\abs{\Theta}_{\mathcal S}^9$
and $\varphi=\eta+d\varphi^*$, we obtain
\begin{equation}
\abs{\varphi}
\le
c_1\left(1+\abs{\Theta}_{\mathcal S}^8\right)
\abs{\Theta}_{\mathcal S},
\label{eq:varphi_pointwise_bound}
\end{equation}
where
$c_1
=
1+d\left[
1+k_3+(1+k_2^2)\left(K+\frac12\right)
\right]>1$.
Combining 
\eqref{eq:gamma_bound} and
\eqref{eq:varphi_pointwise_bound}, and using
$\abs{\Theta}_{\mathcal S}^2
\le\abs{\Theta}_{\mathcal S}
+\abs{\Theta}_{\mathcal S}^9$, yields
\begin{equation}
\begin{aligned}
\abs{(\rho,\delta,\gamma,\varphi)}_{\mathcal S}\le
(3+k_2+c_1)
\left(1+\abs{\Theta}_{\mathcal S}^8\right)
\abs{\Theta}_{\mathcal S}.
\end{aligned}
\label{eq:polar_pointwise_bound}
\end{equation}
Next, using
$N(k_2\rho\bar\delta)\le
1+k_2\abs{\Theta}_{\mathcal S}^2$,
the velocity law \eqref{eq:tilde_v} is upper bounded by
\begin{equation}
\abs{\tilde v} \le
k_1(1+k_2)
\left(1+\abs{\Theta}_{\mathcal S}^2\right)
\abs{\Theta}_{\mathcal S}.
\label{eq:tilde_v_pointwise_bound}
\end{equation}

To bound $\tilde\omega$, we first estimate the
partial derivatives of $\varphi^*$. The expressions \eqref{eq:partial_rho}, \eqref{eq:partial_delta} and \eqref{eq:partial_z} 
in the Appendix are bounded as
$
\abs{\varphi^*_\rho}
\le
(2Kk_2^2+2)\abs{\Theta}_{\mathcal S}^4
+3k_2^2\abs{\Theta}_{\mathcal S}^8,
$
$
\abs{\varphi^*_{\bar\delta}}
\le
(2Kk_2^2+2)\abs{\Theta}_{\mathcal S}^4
+3k_2^2\abs{\Theta}_{\mathcal S}^8,
$ and
$
\abs{\varphi^*_{\bar z}}
\le
1+k_3+K
+\left(Kk_2^2+\frac52\right)\abs{\Theta}_{\mathcal S}^4
+\frac52k_2^2\abs{\Theta}_{\mathcal S}^8.
$
Consequently,
\begin{equation}
\begin{aligned}
\abs{\varphi^*_{\rho}}
+\abs{\varphi^*_{\bar\delta}}
+\abs{\varphi^*_{\bar z}}
\le
c_2\left(1+\abs{\Theta}_{\mathcal S}^8\right),
\end{aligned}
\label{eq:virtual_steering_derivative_bound}
\end{equation}
where
$c_2=1+k_3+K+5Kk_2^2+\frac{13}{2}+\frac{17}{2}k_2^2$.

We next estimate the state derivatives while
retaining the denominator $1+\varphi^2$ from
\eqref{eq:tilde_omega}. By
\eqref{eq:varphi_pointwise_bound}, when
$\abs{\Theta}_{\mathcal S}\le1$, we have that
$\frac{\abs{\varphi}}{1+\varphi^2}
\le\abs{\varphi}
\le2c_1\abs{\Theta}_{\mathcal S}$.
When $\abs{\Theta}_{\mathcal S}\ge1$, we instead use
$\frac{\abs{\varphi}}{1+\varphi^2}
\le\frac12
\le2c_1\abs{\Theta}_{\mathcal S}$.
Therefore, 
\begin{equation}
\frac{\abs{\varphi}}{1+\varphi^2}
\le2c_1\abs{\Theta}_{\mathcal S}.
\label{eq:steering_fraction_bound}
\end{equation}
Using $N\ge1$, $
\frac{\abs{\sin(\rho\bar z-\arctan(k_2\rho\bar\delta))}}{\rho}
\le \abs{\bar z}+k_2\abs{\bar\delta}.
$ and
$\abs{\psi_2}\le1$, and
\eqref{eq:steering_fraction_bound}, we obtain
\begin{equation}
\begin{aligned}[b]
\frac{
\abs{\dot\rho}+\abs{\dot{\bar\delta}}+\abs{\dot{\bar z}}
}{1+\varphi^2}\le &
k_1\left(4+3k_2+k_2^2+\frac{2c_1}{d}\right) \\
&\qquad \times
\left(1+k_2\abs{\Theta}_{\mathcal S}^2\right)
\abs{\Theta}_{\mathcal S}.
\end{aligned}
\label{eq:normalized_derivatives_bound}
\end{equation}
Combining
\eqref{eq:virtual_steering_derivative_bound} with
\eqref{eq:normalized_derivatives_bound}, as well as $
(1+\abs{\Theta}_{\mathcal S}^8)
(1+\abs{\Theta}_{\mathcal S}^2)
\le
2(1+\abs{\Theta}_{\mathcal S}^{10})$, yields
\begin{align}
\frac{\abs{\dot{\varphi}^*}}{1+\varphi^2}
\le
2c_3\left(1+\abs{\Theta}_{\mathcal S}^{10}\right)
\abs{\Theta}_{\mathcal S},
\label{eq:virtual_steering_time_derivative_bound}
\end{align}
where $c_3=k_1c_2(1+k_2)\left(4+3k_2+k_2^2+\frac{2c_1}{d}\right)$.
Therefore, the steering-rate law
\eqref{eq:tilde_omega} satisfies
\begin{equation}
\hspace*{-0.2cm} \abs{\tilde\omega}
\le
k_4\abs{\eta}
+\frac{N}{d}\abs{\bar z}
+d\frac{\abs{\dot{\varphi}^*}}{1+\varphi^2}
\le
c_4
\left(1+\abs{\Theta}_{\mathcal S}^{10}\right)
\abs{\Theta}_{\mathcal S}.
\label{eq:tilde_omega_pointwise_bound}
\end{equation}
with $c_4 = (k_4+\frac{1+k_2}{d}+2dc_3)$.
Finally,
using \eqref{eq:exp_bound_singular_coordinates} in
\eqref{eq:polar_pointwise_bound},
 \eqref{eq:tilde_v_pointwise_bound} and
\eqref{eq:tilde_omega_pointwise_bound}, the bounds
\eqref{eq:polar_bound},
\eqref{eq:tilde_v_bound}, and
\eqref{eq:tilde_omega_bound} follow with
$C_{\rm p}=(3+k_2+c_1)C^9$,
$C_{\tilde v}=k_1(1+k_2)C^3$,
$C_{\tilde\omega}=c_4 C^{11}$, repectively.
\end{proof}

\begin{remark}
Viewing $Y(t)=(\rho(t),\delta(t),\gamma(t),\varphi(t))^\top$
as the output of the range-normalized system
\eqref{eq:good_for_backstepping}
under \eqref{eq:tilde_v} and \eqref{eq:tilde_omega} with state
$\Theta(t)=(\rho(t),\bar\delta(t),\bar z(t),\eta(t))^\top$,
the estimate \eqref{eq:polar_bound} in
Proposition~\ref{prop:output_stab} establishes uniform
global exponential output stability on $\mathcal S$
(cf. def. of UGAOS in \cite{karafyllis2024global}).
Moreover, \eqref{eq:tilde_v_bound} and
\eqref{eq:tilde_omega_bound} ensure that the inputs
$\tilde v(t)$ and $\tilde\omega(t)$ remain bounded
and converge exponentially to zero  as
$\Theta \to 0$ which is consistent with the small control
property in the normalized coordinates $\Theta(t)$. 
Large transient inputs may still occur when $\rho_0$ is small
but $|\delta_0|$ or $|\gamma_0|$ is large. This is to be expected,
since substantial steering and braking efforts are required to park the trailer over a short
remaining distance to target, as reflected by the ratios
$|\delta_0|/\rho_0$ and $|\gamma_0|/\rho_0$.
\end{remark}

\subsection{Attractivity without stability in Cartesian coordinates}

\begin{corollary}
\label{eq:corollary}
Consider \eqref{eq:sordalen_tractor_trailer} with the inputs
\eqref{eq:v_tt} and \eqref{eq:omega_tt}, where
$\tilde v$ and $\tilde\omega$ are given by
\eqref{eq:tilde_v} and \eqref{eq:tilde_omega}, respectively.
For every initial condition $(x_0,y_0,\xi_0,\theta_0)$
satisfying $x_0^2+y_0^2>0$ and
$|\theta_0-\xi_0|<\pi/2$,  there exists $C_{\rm c} > 0$ and $\lambda >0$, such that the estimate
\begin{equation}
\begin{aligned}[b]
|x(t)|+|y(t)|+ &|\xi(t)|
+\tan \abs{\theta(t)-\xi(t)}\\
&\quad\le
C_{\rm c}\left(1+|X_0|_{\mathcal S}^8\right)
|X_0|_{\mathcal S}e^{-\lambda(t-t_0)}
\end{aligned}
\label{eq:cartesian_estimate}
\end{equation}
holds for all $t\ge t_0$, where
\begin{equation}
    X_0  = \left[\frac{x_0^2 + y_0^2 + |\xi_{0}| + 1}{ \sqrt{x_0^2 + y_0^2}}\right]^5 + \tan|\theta_0 - \xi_0|.
\end{equation}
\end{corollary}
\vspace{0.5\baselineskip}

\begin{remark}
Within the domain satisfying the no jackknifing condition,
the corollary excludes a measure zero set of configurations
with the trailer exactly at the target position, where
the polar coordinates are undefined.
If the trailer is misaligned at that position, the tractor
must first move it away before completing the parking maneuver.
The corollary is obtained from
Proposition~\ref{prop:output_stab} using
$|x|+|y|+|\xi|+|\tan(\theta-\xi)|
\le\sqrt{2}\,|(\rho,\delta,\gamma,\varphi)|_{\mathcal S}$.
Moreover, the definition of $X_0$ gives
$|\bar\delta_0|\le b_1X_0$,
$|\bar z_0|\le b_2X_0$, and
$|\eta_0|\le b_3X_0$, which, together with
$\rho_0\le X_0$, imply
$|(\rho_0,\bar\delta_0,\bar z_0,\eta_0)|_{\mathcal S}
\le b_4X_0$
for suitable constants $b_1,b_2,b_3,b_4>0$.
The bound \eqref{eq:cartesian_estimate} does not express
stability in Cartesian coordinates. %
Instead, it describes
an equilibrium that is globally Lagrange stable and globally
uniformly exponentially attractive, but Lyapunov unstable.
Together, these properties constitute global uniform Lagrange
asymptotic stability (\emph{GULAS}). In this setting, Lyapunov
instability reflects the structural obstruction imposed by the
Brockett-Ryan-Coron-Rosier conditions on nonholonomic systems. Thus, trajectories remain globally bounded and approach the origin exponentially, although the origin lacks Lyapunov stability in Cartesian coordinates.
\end{remark}

\begin{figure}
    \includegraphics[width=0.87\linewidth]{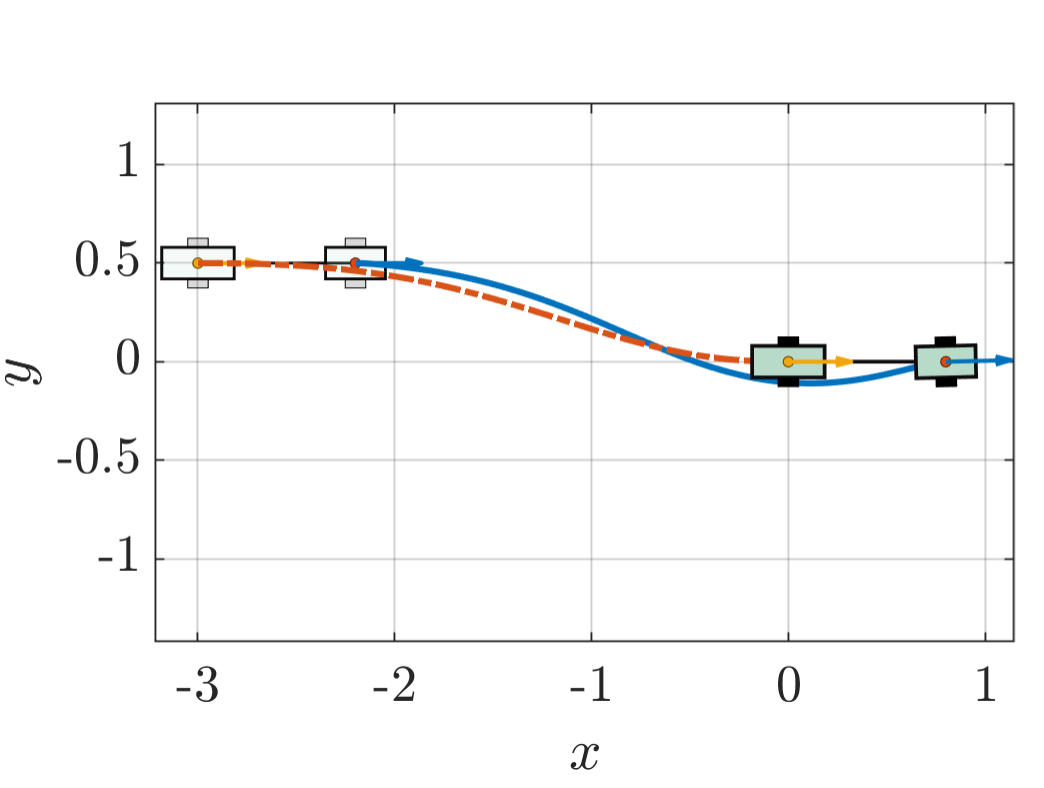}
\caption{Parking trajectories of
\eqref{eq:sordalen_tractor_trailer} under
\eqref{eq:tilde_v}--\eqref{eq:tilde_omega}, with
\eqref{eq:v_tt}--\eqref{eq:omega_tt}.
Solid blue and dashed red curves show the tractor and trailer
trajectories, respectively and blue and orange arrows mark their respective initial
and final headings.}
    \label{fig:cartesian_pp_trajectories}
\end{figure}
\begin{figure}
\hspace*{-0.7cm}
    \includegraphics[width=1\linewidth]{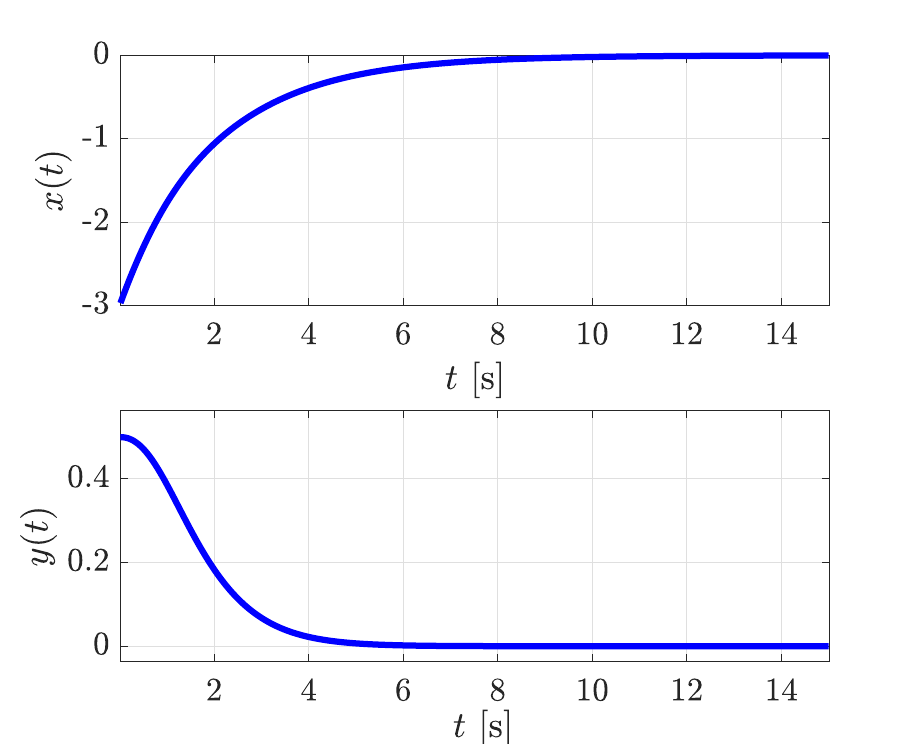}
    \caption{Time evolution of the trailer axle position $x(t)$ (top) and $y(t)$ (bottom) for \eqref{eq:sordalen_tractor_trailer} under the feedback laws \eqref{eq:v_tt} and \eqref{eq:omega_tt}, with \eqref{eq:tilde_v} and \eqref{eq:tilde_omega}, showing convergence from $(x_0,y_0)=(-3,0.5)$ to the target position $(0,0)$.}
    \label{fig:x_y_plots}
\end{figure}

\begin{figure}[t]
\centering
    \hspace*{-0.5cm}\includegraphics[scale = 0.54]{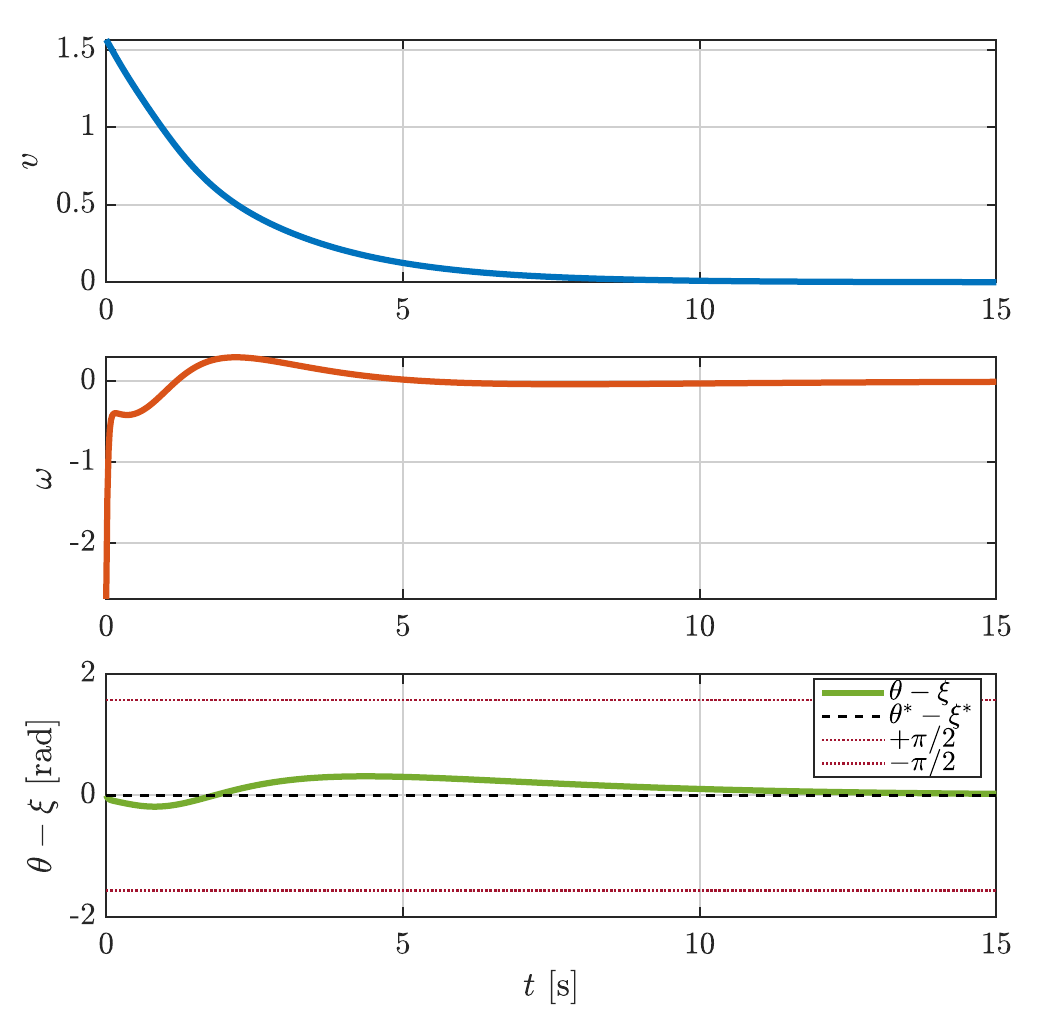}
\caption{Control inputs $v$ and $\omega$ given by
\eqref{eq:v_tt} and \eqref{eq:omega_tt}, with
\eqref{eq:tilde_v} and \eqref{eq:tilde_omega}, and relative
heading $\theta-\xi$ for the parking maneuver in
Fig.~\ref{fig:cartesian_pp_trajectories}.}
\label{fig:v_theta_trajectories}
\end{figure}

\section{Simulation Results}
Figures~\ref{fig:cartesian_pp_trajectories},~\ref{fig:x_y_plots} and
\ref{fig:v_theta_trajectories} illustrate a forward parking
maneuver from $(x_0,y_0,\theta_0,\xi_0)=(-3,0.5,0,0)$,
with hitch-length $d=0.8$ and gains
$k_1=k_4=0.5$, $k_3 = 1$ and $k_2=1.5$.
The trailer approaches the desired configuration
$(x^*,y^*,\theta^*,\xi^*)=(0,0,0,0)$, while the inputs
$v$ and $\omega$ converge to zero.
The relative angle $\theta-\xi$ remains strictly between
$-\pi/2$ and $\pi/2$ throughout the maneuver, preventing
jackknifing and tending to zero as the tractor and trailer
align with the target heading.

\section{Conclusion}
We developed smooth state feedback laws for parking a unicycle tractor-trailer through backstepping in range-normalized polar coordinates. The design achieves global exponential stability in the normalized coordinates, global exponential output stability in polar coordinates, and almost global exponential attractivity in Cartesian coordinates, while preventing jackknifing. The presented feedback laws generate forward-only motion and do not enforce prescribed input bounds.  
The present design achieves exponential convergence
with known hitch length and can be implemented using the tractor's
position. Our adaptive companion design~\cite{todorovski2027adaptive}
accommodates an unknown hitch length, but guarantees only asymptotic
convergence and requires the trailer's position.

\section*{Appendix}
\begin{remark}[Derivative of the virtual steering law]
For $\varphi^*$ defined in \eqref{eq:virtual_input_varphi},
the chain rule gives
\begin{equation}
\frac{\mathrm d\varphi^*}{\mathrm dt}
=
\varphi_\rho^*\dot\rho
+\varphi_{\bar\delta}^*\dot{\bar\delta}
+\varphi_{\bar z}^*\dot{\bar z},
\end{equation}
where $(\dot{\rho},\dot{\bar{\delta}},\dot{\bar{z}})$ are given in \eqref{eq:rho_dot}, \eqref{eq:bar_delta_dot} and \eqref{eq:bar_z_dot}, respectively and the partial derivatives are given by
\begin{align}
\varphi_{\rho}^{*}
={}&
\rho\bar{z}
\Big[
k_2^2\bar{\delta}^2
\left(
2K+
\left(\rho^2+\bar{\delta}^2+\bar{z}^2\right)^2
\right)
\nonumber \\
&\qquad \qquad \qquad \qquad +2N^2
\left(\rho^2+\bar{\delta}^2+\bar{z}^2\right)
\Big] \label{eq:partial_rho},
\\[2mm]
\varphi_{\bar{\delta}}^{*}
={}&
\bar{\delta}\bar{z}
\Big[
k_2^2\rho^2
\left(
2K+
\left(\rho^2+\bar{\delta}^2+\bar{z}^2\right)^2
\right) \nonumber \\
&\qquad \qquad \qquad \qquad +2N^2
\left(\rho^2+\bar{\delta}^2+\bar{z}^2\right)
\Big] \label{eq:partial_delta},
\\[2mm]
\varphi_{\bar{z}}^{*}
={}&
1+k_3
+\frac{N^2}{2}
\left(
2K
+\left(\rho^2+\bar{\delta}^2+\bar{z}^2\right)
\left(\rho^2+\bar{\delta}^2+5\bar{z}^2\right)
\right). \label{eq:partial_z}
\end{align}

\end{remark}


\clearpage


\begin{thebibliography}{10}
\providecommand{\url}[1]{#1}
\csname url@samestyle\endcsname
\providecommand{\newblock}{\relax}
\providecommand{\bibinfo}[2]{#2}
\providecommand{\BIBentrySTDinterwordspacing}{\spaceskip=0pt\relax}
\providecommand{\BIBentryALTinterwordstretchfactor}{4}
\providecommand{\BIBentryALTinterwordspacing}{\spaceskip=\fontdimen2\font plus
\BIBentryALTinterwordstretchfactor\fontdimen3\font minus
  \fontdimen4\font\relax}
\providecommand{\BIBforeignlanguage}[2]{{%
\expandafter\ifx\csname l@#1\endcsname\relax
\typeout{** WARNING: IEEEtran.bst: No hyphenation pattern has been}%
\typeout{** loaded for the language `#1'. Using the pattern for}%
\typeout{** the default language instead.}%
\else
\language=\csname l@#1\endcsname
\fi
#2}}
\providecommand{\BIBdecl}{\relax}
\BIBdecl

\bibitem{yang2025review}
Y.~Yang, L.~Gao, D.~Li, B.~Jia, Z.~Hu, S.~Xie, and M.~Fu, ``A review of
  trajectory planning and tracking methods for the tractor-trailer system,''
  \emph{IEEE Intelligent Transportation Systems Magazine}, 2025.

\bibitem{li2019tractor}
B.~Li, T.~Acarman, Y.~Zhang, L.~Zhang, C.~Yaman, and Q.~Kong, ``Tractor-trailer
  vehicle trajectory planning in narrow environments with a progressively
  constrained optimal control approach,'' \emph{IEEE Transactions on
  Intelligent Vehicles}, vol.~5, no.~3, pp. 414--425, 2019.

\bibitem{tilbury1995trajectory}
D.~Tilbury, R.~M. Murray, and S.~S. Sastry, ``Trajectory generation for the
  n-trailer problem using goursat normal form,'' \emph{IEEE Transactions on
  Automatic Control}, vol.~40, no.~5, pp. 802--819, 1995.

\bibitem{ljungqvist2019path}
O.~Ljungqvist, N.~Evestedt, D.~Axehill, M.~Cirillo, and H.~Pettersson, ``A path
  planning and path-following control framework for a general 2-trailer with a
  car-like tractor,'' \emph{Journal of field robotics}, vol.~36, no.~8, pp.
  1345--1377, 2019.

\bibitem{ma2025hierarchical}
H.~Ma, T.~Zhang, N.~Li, S.~Di~Cairano, and Y.~Wang, ``A hierarchical approach
  for tractor-trailer motion planning using graph search and reinforcement
  learning,'' in \emph{2025 European Control Conference (ECC)}.\hskip 1em plus
  0.5em minus 0.4em\relax IEEE, 2025, pp. 1803--1808.

\bibitem{rouchon1993flatness}
P.~Rouchon, M.~Fliess, J.~L{\'e}vine, and P.~Martin, ``Flatness and motion
  planning: the car with n trailers,'' in \emph{Proc. ECC’93, Groningen},
  1993, pp. 1518--1522.

\bibitem{altafini2001feedback}
C.~Altafini, A.~Speranzon, and B.~Wahlberg, ``A feedback control scheme for
  reversing a truck and trailer vehicle,'' \emph{IEEE Transactions on Robotics
  and Automation}, vol.~17, no.~6, pp. 915--922, 2001.

\bibitem{astolfi2004}
A.~Astolfi, P.~Bolzern, and A.~Locatelli, ``Path-tracking of a tractor-trailer
  vehicle along rectilinear and circular paths: a lyapunov-based approach,''
  \emph{IEEE Transactions on Robotics and Automation}, vol.~20, no.~1, pp.
  154--160, 2004.

\bibitem{jiang2010controlling}
Z.-P. Jiang, ``Controlling underactuated mechanical systems: A review and open
  problems,'' \emph{Advances in the theory of control, signals and systems with
  physical modeling}, pp. 77--88, 2010.

\bibitem{brockett1983asymptotic}
R.~W. Brockett, ``{Asymptotic stability and feedback stabilization},'' in
  \emph{Differential Geometric Control Theory}, ser. Progress in Mathematics,
  R.~W. Brockett, R.~S. Millman, and H.~J. Sussmann, Eds.\hskip 1em plus 0.5em
  minus 0.4em\relax Boston: Birkh{\"a}user, 1983, vol.~27, pp. 181--191.

\bibitem{ryan1994brockett}
E.~P. Ryan, ``On {B}rockett’s condition for smooth stabilizability and its
  necessity in a context of nonsmooth feedback,'' \emph{SIAM Journal on Control
  and Optimization}, vol.~32, no.~6, pp. 1597--1604, 1994.

\bibitem{coron1994relation}
J.-M. Coron and L.~Rosier, ``A relation between continuous time-varying and
  discontinuous feedback stabilization,'' \emph{J. Math. Syst., Estimation,
  Control}, vol.~4, pp. 67--84, 1994.

\bibitem{sordalen1993conversion}
O.~J. Sordalen, ``Conversion of the kinematics of a car with n trailers into a
  chained form,'' in \emph{[1993] Proceedings IEEE International Conference on
  Robotics and Automation}.\hskip 1em plus 0.5em minus 0.4em\relax IEEE, 1993,
  pp. 382--387.

\bibitem{sordalen1993exponential}
O.~J. S{\o}rdalen and K.~Y. Wichlund, ``Exponential stabilization of a car with
  {n} trailers,'' in \emph{Proceedings of the 32nd IEEE Conference on Decision
  and Control}, 1993, pp. 978--983.

\bibitem{lizarraga2001approximation}
D.~A. Liz{\'a}rraga, P.~Morin, and C.~Samson, ``Chained form approximation of a
  driftless system. application to the exponential stabilization of the general
  {N}-trailer system,'' \emph{International Journal of Control}, vol.~74,
  no.~16, pp. 1612--1629, 2001.

\bibitem{vendittelli2000stabilization}
M.~Vendittelli and G.~Oriolo, ``Stabilization of the general two-trailer
  system,'' in \emph{Proceedings of the IEEE International Conference on
  Robotics and Automation}, vol.~2, 2000, pp. 1817--1823.

\bibitem{khalaji2016stabilization}
A.~K. Khalaji and S.~A.~A. Moosavian, ``Stabilization of a tractor-trailer
  wheeled robot,'' \emph{Journal of Mechanical Science and Technology},
  vol.~30, no.~1, pp. 421--428, 2016.

\bibitem{michalek2012vfo}
M.~Micha{\l}ek, ``Application of the {VFO} method to set-point control for the
  {N}-trailer vehicle with off-axle hitching,'' \emph{International Journal of
  Control}, vol.~85, no.~5, pp. 502--521, 2012.

\bibitem{pazderski2012transverse}
D.~Pazderski, K.~Koz{\l}owski, and D.~K. Wa{\'s}kowicz, ``Control of a
  unicycle-like robot with trailers using transverse function approach,''
  \emph{Bulletin of the Polish Academy of Sciences: Technical Sciences},
  vol.~60, no.~3, pp. 557--579, 2012.

\bibitem{todorovski2026nonholonomicrobotparkingfeedback}
\BIBentryALTinterwordspacing
V.~Todorovski, K.~H. Kim, A.~Astolfi, and M.~Krstic, ``Nonholonomic {R}obot
  {P}arking by {F}eedback--{P}art {I}: {M}odular {S}trict {CLF} {D}esigns,''
  \emph{IEEE Transactions on Automatic Control}, to appear. [Online].
  Available: \url{https://arxiv.org/abs/2511.15119}
\BIBentrySTDinterwordspacing

\bibitem{kim2025nonholonomicrobotparkingfeedback}
\BIBentryALTinterwordspacing
K.~H. Kim, V.~Todorovski, and M.~Krsti{\'c}, ``{N}onholonomic {R}obot {P}arking
  by {F}eedback--{P}art {II}: {N}onmodular, {I}nverse {O}ptimal, {A}daptive,
  {P}rescribed/{F}ixed-{T}ime and {S}afe {D}esigns,'' \emph{IEEE Transactions
  on Automatic Control}, to appear. [Online]. Available:
  \url{https://arxiv.org/abs/2511.15219}
\BIBentrySTDinterwordspacing

\bibitem{todorovski2026global}
\BIBentryALTinterwordspacing
V.~Todorovski, K.~H. Kim, A.~Astolfi, and M.~Krsti{\'c}, ``Global exponential
  stabilization of the kinematic bicycle model of a car in polar coordinates,''
  in \emph{IEEE Conference on Decision and Control (CDC)}, 2026, accepted, to
  appear. [Online]. Available: \url{https://arxiv.org/abs/2607.26442}
\BIBentrySTDinterwordspacing

\bibitem{kim2026spherical3d}
\BIBentryALTinterwordspacing
K.~H. Kim, V.~Todorovski, and M.~Krstic, ``Global exponential stabilization of
  a {3D} nonholonomic vehicle in spherical coordinates,'' 2026. [Online].
  Available: \url{https://arxiv.org/abs/2609.24192}
\BIBentrySTDinterwordspacing

\bibitem{karafyllis2024global}
I.~Karafyllis and M.~Krstic, ``Global stability notions to enhance the rigor
  and robustness of adaptive control,'' \emph{arXiv preprint arXiv:2410.16691},
  2024.

\bibitem{todorovski2027adaptive}
V.~Todorovski, Y.~Wang, and M.~Krsti{\'c}, ``{Adaptive Control of a Unicycle
  Tractor-Trailer with Unknown Hitch Length in Polar Coordinates},'' 2027,
  submitted to the American Control Conference (ACC).

\end{thebibliography}
\end{document}